\documentclass[11pt,leqno]{article}
\usepackage[margin=1in]{geometry}
\usepackage{amsmath,amsthm}
\usepackage[authoryear,round]{natbib}
\usepackage{url}
\usepackage{setspace}
\usepackage{tikz}

\newtheorem{proposition}{Proposition}
\newcommand{\Imrohoroglu}{\.{I}mrohoro\u{g}lu}

\title{\vspace{-1.5cm}\textbf{Cheap Robots}}
\author{Jeremy Bertomeu\thanks{Olin Business School, Washington University in St.\ Louis, One Brookings Drive, St.\ Louis, MO 63130. Email: \texttt{bjeremy@wustl.edu}.}}
\date{}

\begin{document}
\maketitle
\onehalfspacing
\begin{abstract}
\noindent
Ever cheaper robots can reduce lifetime welfare even when every generation becomes a capital owner. In a two-period overlapping-generations economy, labor and robots produce consumption goods and new robots, while land is in fixed supply. Improving robot production raises output and retirement consumption but lowers wages. Successive generations become worse off when households are sufficiently impatient or land's income share is sufficiently large. A permanent tax on land rents finances transfers to the young and raises long-run growth. However, in all but one calibration from prior literature, successive generations become better off even in the absence of intergenerational transfers.\end{abstract}

\vspace{0.3cm}

\vspace{0.5cm}

\newpage

\section{Introduction}
\onehalfspacing

In ``Moore's Law for Everything,'' \citet{Altman2021} argues that machines will increasingly perform work now done by people and advocates a fund to ``directly distribute ownership and wealth to citizens.'' His proposal would tax fixed assets to distribute money and shares to adults. Such proposals address a concern that is particularly relevant for generations entering the economy without wealth: their initial income comes from work, whereas existing asset owners receive much of the income generated by automation. Yet cheaper machines also make capital ownership more affordable. Assessing whether new generations benefit therefore requires accounting for both their labor income and the prices at which they acquire productive assets.

We study this question in a two-period overlapping-generations economy. Young households work and save; old households own robots and land and consume the proceeds. Labor and robots are perfect substitutes in producing both consumption goods and new robots. Land is in fixed supply and is also required to produce consumption goods. As robot manufacturing becomes more productive, the price of a new robot falls faster than the wage. Eventually, each generation purchases more robots even though its saving, measured in consumption goods, declines. Output and retirement consumption grow without bound, while young consumption converges to zero.

Whether successive generations become better off depends on the weight they place on retirement consumption and the share of output accruing to land. With logarithmic preferences, lifetime utility eventually declines if the land share exceeds the fraction of income that young households save. Under the same condition, every sufficiently late birth cohort prefers slower improvement in robot manufacturing, holding initial productivity and capital fixed. Despite this, a plausible calibration of the model suggests increasing lifetime welfare when the input in fixed supply is interpreted as land. 

Even if the condition does not hold, a permanent positive tax on land rents, rebated to young households, eventually raises consumption at both ages relative to the benchmark economy. It also permits investment to grow with the services supplied by existing robots, so output grows faster than under wage-financed saving alone. We further construct a time-varying tax that increases consumption at both ages for every generation born from the reform onward. Its rate converges to zero even though transfers become large enough to sustain increasing consumption when young. 

The closest antecedent to the analysis is \citet{SachsBenzellLagarda2015}, who study the welfare effects of automation in a two-period overlapping-generations economy. In their model, an increase in robot productivity raises the return on saving but reduces wages by crowding out conventional capital that complements labor. Instead, the mechanism for the current model focuses on investment-specific technological change, in that technical progress reduces the cost of producing robots, and robot accumulation lowers wages. Consequently, physical capital accumulation continues even as saving measured in consumption goods converges to zero.

The model draws on several strands of the literature on the effects of automation on capital accumulation, factor prices, and intergenerational welfare. \citet{SachsKotlikoff2012} show how the substitution of machines for young workers can reduce wages and investment, while \citet{GasteigerPrettner2022} show that declining labor income can prevent sustained growth despite improvements in automation. Declining wages also reduce saving in this model, but technological progress in robot production lowers the price of capital sufficiently for the robot stock to grow without bound. As in \citet{RayMookherjee2022}, robots can be used to produce additional robots. The decline in wages arises from the presence of a complementary input in fixed supply, a mechanism also discussed by \citet{KorinekStiglitz2019}, who also examine how the resulting rents can finance redistribution.
Finally, in a recent study, \citet{DongLiuSunWang2026} relate the welfare effects of marginal improvements in automation to the dynamic efficiency of the economy, characterizing the conditions under which such improvements benefit every generation.

\section{The Model}

Time is discrete, $t=0,1,\ldots$. A unit mass of identical households is born at each date and lives for two periods, as in \citet{Diamond1965}. A household works when young, supplying one unit of labor inelastically, and retires when old. The generation born at date $t$ has preferences
\begin{equation}\label{eq:preferences}
 U_t=\log c_t^y+\beta\log c_{t+1}^o,\qquad \beta>0.
\end{equation}
Newborn households have no assets. There are no bequests, population growth, or uncertainty. The initial old, who are already retired at date 0, own all land and a stock of robots $K_0\geq0$.

Land is in fixed supply, normalized to one. Each robot supplies one unit of services, perfectly substitutable for one unit of human labor. Robots depreciate completely after one period; land does not depreciate. Competitive firms produce consumption goods from land $T$ and services $X$ according to $T^{1-\alpha}X^\alpha$, where $0<\alpha<1$. A second competitive sector uses $M_t$ units of services to produce $B_tM_t$ robots available at date $t+1$. Existing robots can therefore produce new robots. Aggregate resources satisfy
\begin{align}
 X_t&=1+K_t-M_t, & Y_t&=X_t^\alpha,\label{eq:resources}\\
 K_{t+1}&=B_tM_t, & c_t^y+c_t^o&=Y_t.\label{eq:capital}
\end{align}
Robot manufacturing productivity follows
\begin{equation}\label{eq:geometric}
 B_t=B_0G^t,\qquad G>1.
\end{equation}
Households finance the production of robots through saving. Improvements in manufacturing productivity are exogenous and fully anticipated.

The consumption good is the numeraire. Let $w_t$ denote the wage, $q_t$ the price of a new robot, $d_t$ the rent on one unit of land, and $p_t$ the price of land after the current rent has been paid. Profit maximization and zero profits in robot manufacturing imply
\begin{equation}\label{eq:prices}
 w_t=\alpha X_t^{\alpha-1},\qquad
 d_t=(1-\alpha)X_t^\alpha,\qquad
 q_t=\frac{w_t}{B_t}.
\end{equation}
The rental payment for a robot equals the wage because robot services and labor are perfect substitutes. Land rents equal the share $1-\alpha$ of output of consumption goods.

A young household purchases $k_{t+1}$ robots and $a_{t+1}$ units of land, subject to
\begin{align}
 c_t^y+q_tk_{t+1}+p_ta_{t+1}&=w_t,\label{eq:youngbudget}\\
 c_{t+1}^o&=w_{t+1}k_{t+1}+(d_{t+1}+p_{t+1})a_{t+1},\label{eq:oldbudget}
\end{align}
with nonnegative asset holdings. When both assets are held, their gross returns are equal:
\begin{equation}\label{eq:arbitrage}
 R_{t+1}=\frac{w_{t+1}}{q_t}
 =\frac{d_{t+1}+p_{t+1}}{p_t}.
\end{equation}
The young purchase the land from the old, who receive both the current rent and the sale price. Future generations cannot trade before they are born.

A competitive equilibrium consists of household consumption and asset choices, firms' production plans, and prices such that households maximize utility subject to their budgets, firms maximize profits taking prices as given, and the markets for goods, labor, robots, and land clear. Let $s=\beta/(1+\beta)$ denote the saving rate implied by logarithmic preferences. It is assumed that
\begin{equation}\label{eq:interiority}
 B_0>1+\frac{1-\alpha}{\alpha s},
\end{equation}
which ensures positive investment in robots. All proofs appear in the Appendix.

\section{Equilibrium}

Young households save the fraction $s$ of labor income. Asset-market clearing therefore requires
\begin{equation}\label{eq:saving}
 q_tK_{t+1}+p_t=sw_t,
 \qquad c_t^y=(1-s)w_t.
\end{equation}
Substituting $K_{t+1}=B_tM_t$ and $q_t=w_t/B_t$ into the
saving equation yields $M_t+p_t/w_t=s$. Thus purchases of land reduce the services that the young can finance in robot manufacturing. 

Let $S_t$ denote the present value of a wage payment at each future date, in units of the current wage. Discounting these payments at equilibrium returns and using $R_{t+1}=B_tw_{t+1}/w_t$ yields
\begin{equation}\label{eq:S}
 S_t=\sum_{n=1}^{\infty}
 \left(\prod_{j=0}^{n-1}B_{t+j}\right)^{-1},
 \qquad B_tS_t=1+S_{t+1}.
\end{equation}
This series converges by \eqref{eq:interiority}.

\begin{proposition}\label{prop:equilibrium}
A competitive equilibrium exists, and aggregate capital, production, consumption, and prices are unique. The services allocated to robot production and the land price satisfy
\begin{equation}\label{eq:baselineM}
 M_t=\alpha s-(1-\alpha)S_t,\qquad
 \frac{p_t}{w_t}=(1-\alpha)(s+S_t),\qquad
 K_{t+1}=B_tM_t.
\end{equation}
For every $t\geq1$, 
\begin{align}
 X_t&=\alpha(1-s+sB_{t-1}), &
 w_t&=\alpha^\alpha(1-s+sB_{t-1})^{\alpha-1},\label{eq:exactX}\\
 Y_t&=\alpha^\alpha(1-s+sB_{t-1})^\alpha, &
 c_t^y&=(1-s)w_t,\quad c_t^o=sB_{t-1}w_t.\label{eq:exactconsumption}
\end{align}
\end{proposition}

Suppose that productivity in robot manufacturing increases without 
bound, i.e., $B_t\to\infty$. Then $S_t\to 0$ and $M_t\to\alpha s$. 
Equation~\eqref{eq:baselineM} implies that 
$K_{t+1}/B_t\to\alpha s$. Although wages and saving converge to zero, 
the price of new robots falls sufficiently fast for the robot stock 
to grow without bound. From \eqref{eq:exactX}--\eqref{eq:exactconsumption}, 
output and consumption when old also grow without bound, while 
consumption when young converges to zero.

Land rents increase without bound as output increases, but the price 
of land converges to zero. Indeed, \eqref{eq:baselineM} implies that 
$p_t/w_t\to(1-\alpha)s$. To understand why the price of land falls 
despite rising rents, consider the gross return on robot investment:
\begin{equation}\label{eq:return}
 R_{t+1}=B_t
 \left(\frac{1-s+sB_t}{1-s+sB_{t-1}}\right)^{\alpha-1}
 \sim B_t^\alpha B_{t-1}^{1-\alpha}.
\end{equation}
As the return on robot investment increases without bound, the price 
of land must fall sufficiently relative to its rents to equalize 
the returns on the two assets. Thus, despite declining labor income, 
successive generations acquire an increasingly large stock of robots 
and the entire supply of land.

\section{Geometric Growth and Lifetime Welfare}\label{sec:welfare}

Suppose that productivity in robot manufacturing grows at a
constant rate, so that $B_t=B_0G^t$, where $G>1$ is the gross
growth rate of productivity. Equation~\eqref{eq:exactconsumption}
implies that consumption when young converges to zero, whereas
consumption when old grows without bound. Whether successive
generations benefit from technological progress depends on
whether the increase in retirement consumption compensates
for the decline in consumption when young.

\begin{proposition}\label{prop:welfare}
The difference in lifetime utility between successive generations satisfies
\begin{equation}\label{eq:utilitygrowth}
 \lim_{t\to\infty}(U_{t+1}-U_t)
 =[\alpha(1+\beta)-1]\log G.
\end{equation}
If $1-\alpha>s$, lifetime utility eventually decreases across successive generations and tends to $-\infty$. If $1-\alpha=s$, it converges to a finite limit. If $1-\alpha<s$, it tends to $\infty$. When $1-\alpha>s$, a higher $G$ also reduces the welfare of every sufficiently late birth cohort, holding $B_0$ and $K_0$ fixed.
\end{proposition}

The decline in consumption when young contributes $(\alpha-1)\log G$ to \eqref{eq:utilitygrowth}, while the increase in retirement consumption contributes $\beta\alpha\log G$. Successive generations become worse off when the first effect dominates. The condition $1-\alpha>s$ expresses this comparison in terms of the land share and the saving rate. A larger land share reduces the growth of output of consumption goods relative to the expansion in robot services, while a lower discount factor reduces the weight on the gain in retirement consumption.

Note that for $t\geq1$, the labor share of total final output is
\begin{equation}\label{eq:laborshare}
 \frac{w_t}{Y_t+q_tK_{t+1}}
 =\frac{1}{1-s+sB_{t-1}+M_t}\longrightarrow0.
\end{equation}
This limit holds on both sides of the welfare threshold. Workers receive vanishing labor income but acquire increasing retirement income, so the labor share alone does not determine their lifetime welfare.

Interestingly, the welfare condition depends on the land share and preferences, not on the (largely unobservable) asymptotic growth rate of robot productivity, allowing for some evaluation of whether the condition will be satisfied. Table~\ref{tab:calibrations} reports four values for the land share and three for the discount factor drawn from the literature. The discount factors are expressed over a 30-year period.

\begin{table}[t]
\centering
\caption{Land income shares and discount factors}
\label{tab:calibrations}
\small
\begin{tabular}{p{0.45\linewidth}p{0.45\linewidth}}
\hline
Land share, $1-\alpha$ & Discount factor, $\beta$ \\
\hline
(1) \citet{IIJ1999}: $0.033$ & (A) \citet{SongStoreslettenZilibotti2012}: $0.973^{30}=0.440$ \\[3pt]
(2) \citet{CaselliColeman2001}, \citet{ValentinyiHerrendorf2008}: $0.06$ & (B) \citet{IIJ1999}: $0.958^{30}=0.276$ \\[3pt]

(3) \citet{CaselliFeyrer2007}: $0.08$ & (C) \citet{CarrollSlacalekTokuokaWhite2017}: $0.9814^{120}=0.105$ \\[3pt]
(4) \citet{Albouy2009}: $0.10$ & \\
\hline
\end{tabular}
\par\medskip
\begin{minipage}{0.95\linewidth}\footnotesize
\textit{Notes:} The consumption-sector share in \citet{ValentinyiHerrendorf2008} most closely matches the model. The 10 percent share in \citet{Albouy2009} is a calibration assumption. The quarterly discount factor in (C) is the mean from a life-cycle specification with heterogeneous preferences; we use it as a representative value. All preference specifications use logarithmic utility.
\end{minipage}
\end{table}

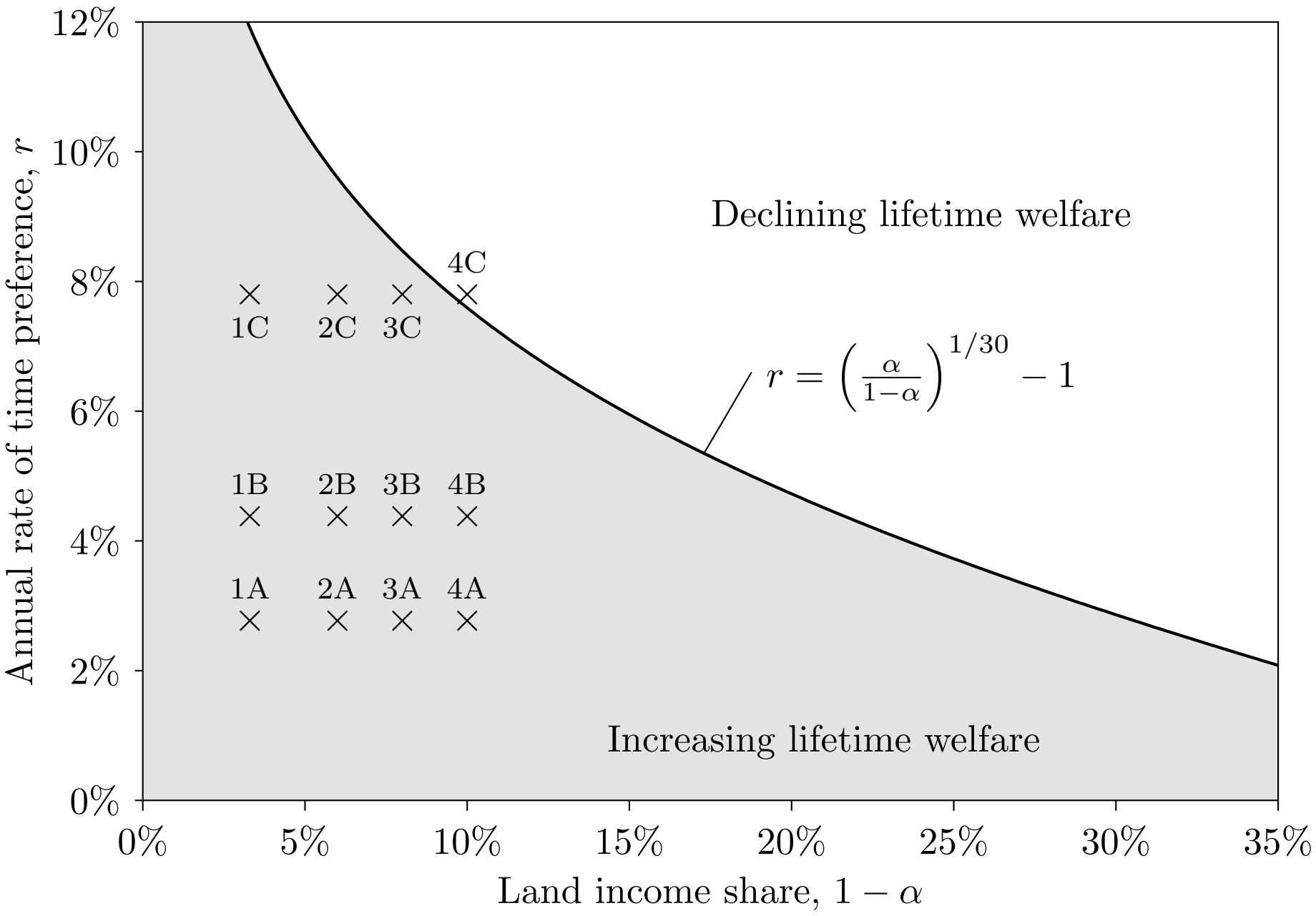
\begin{figure}[t]
\centering
\begin{tikzpicture}[x=0.30cm,y=0.60cm,font=\small]
    \pgfmathsetmacro{\xcut}{100/(1+1.12^30)}
    \begin{scope}
        \clip (0,0) rectangle (35,12);
        \fill[gray!22]
            (0,0) -- (0,12) -- (\xcut,12)
            -- plot[domain=\xcut:35,samples=150,variable=\x]
                (\x,{100*((100/\x-1)^(1/30)-1)})
            -- (35,0) -- cycle;
        \draw[thick]
            plot[domain=\xcut:35,samples=150,variable=\x]
                (\x,{100*((100/\x-1)^(1/30)-1)});
    \end{scope}

    \draw (0,0) rectangle (35,12);
    \foreach \x in {0,5,...,35} {
        \draw (\x,0) -- (\x,-0.16)
            node[below] {\x\%};
    }
    \foreach \y in {0,2,...,12} {
        \draw (0,\y) -- (-0.24,\y)
            node[left] {\y\%};
    }
    \node[below] at (17.5,-0.95) {Land income share, $1-\alpha$};
    \node[rotate=90] at (-3.7,6) {Annual rate of time preference, $r$};

    \pgfmathsetmacro{\rateA}{100*(1/0.973-1)}
    \pgfmathsetmacro{\rateB}{100*(1/0.958-1)}
    \pgfmathsetmacro{\rateC}{100*(1/0.9814^4-1)}

    \foreach \letter/\rate/\pos in {A/\rateA/above,B/\rateB/above,C/\rateC/below} {
        \foreach \i/\x in {1/3.3,2/6,3/8,4/10} {
            \node[inner sep=0pt,font=\normalsize] at (\x,\rate) {$\times$};
            \ifnum\i=4
                \node[above=2pt,font=\scriptsize] at (\x,\rate) {\i\letter};
            \else
                \node[\pos=2pt,font=\scriptsize] at (\x,\rate) {\i\letter};
            \fi
        }
    }

    \node at (21,0.9) {Increasing lifetime welfare};
    \node at (24,9.0) {Declining lifetime welfare};
    \node (boundary) at (24,6.6)
        {$r=\left(\frac{\alpha}{1-\alpha}\right)^{1/30}-1$};
    \draw (boundary.west) -- (17.3,{100*((100/17.3-1)^(1/30)-1)});
\end{tikzpicture}

\caption{Land income shares, impatience, and lifetime welfare}
\label{fig:welfareboundary}
\begin{minipage}{0.95\linewidth}\footnotesize
\textit{Notes:} Each cross combines a land share (1--4) and a preference parameter (A--C) from Table~\ref{tab:calibrations}. The gray region denotes increasing long-run lifetime welfare. On the boundary, lifetime utility converges to a finite limit.
\end{minipage}
\end{figure}

Figure~\ref{fig:welfareboundary} combines the land shares and discount factors in Table~\ref{tab:calibrations}. To express impatience in annual units, let $r$ denote the annual rate of time preference, so that $\beta=(1+r)^{-30}$. Lifetime utility increases without bound if
\begin{equation*}
 r<\left(\frac{\alpha}{1-\alpha}\right)^{1/30}-1.
\end{equation*}
Eleven of the twelve combinations satisfy this condition. The exception pairs the largest land share (10 percent) with the highest rate of time preference. Thus, most of the parameter values considered imply rising lifetime welfare in the absence of intergenerational transfers, despite declining consumption when young. The comparison is conditional on the model's constant land share and logarithmic preferences.

\section{Taxes on Land Rents}\label{sec:policy}

Even when technological progress raises lifetime welfare, 
consumption when young converges to zero. The government can
supplement labor income by redistributing part of the income
of the old to the young. Land rents then provide a natural tax base
because they increase with output even as wages decline.

Suppose that the government commits at date 0 to a sequence
of tax rates $\{\tau_t\}$ on land rents and transfers the
proceeds to young households. Disposable income when young
is then $w_t+\tau_t d_t$. The saving rate remains $s$ under
logarithmic preferences, and asset-market clearing and
equality of after-tax returns require
\begin{align}
 q_tK_{t+1}+p_t&=s(w_t+\tau_t d_t),\label{eq:taxsaving}\\
 \frac{w_{t+1}}{q_t}&=
 \frac{(1-\tau_{t+1})d_{t+1}+p_{t+1}}{p_t}.
 \label{eq:taxarb}
\end{align}
Unlike the proposal discussed in the introduction, the tax is levied on land rents rather than on the market value of land. This distinction is important because technological progress increases land rents while reducing land prices. A tax on land values would therefore yield vanishing revenue at any bounded tax rate, whereas a tax on rents would yield increasing revenue along the untaxed equilibrium path.

Throughout the analysis, superscripts
$\tau$ and $0$ denote the equilibria with and without taxation,
respectively.

The next proposition characterizes growth and welfare with a constant tax rate.

\begin{proposition}\label{prop:policy}
Suppose that $\tau_t=\tau\in(0,1)$ at every date.
A competitive equilibrium exists, and aggregate capital, production, consumption, and prices are unique. Services allocated to robot production satisfy
\begin{equation}\label{eq:taxM}
 M_t^\tau=
 \frac{s\tau(1-\alpha)(1+K_t^\tau)+\alpha s
 -(1-\tau)(1-\alpha)S_t}
 {1-(1-s)\tau(1-\alpha)},
 \qquad K_{t+1}^\tau=B_tM_t^\tau.
\end{equation}
For every $\tau\in(0,1)$,
\begin{equation}\label{eq:taxlimits}
 c_t^{y,\tau},c_t^{o,\tau}\longrightarrow\infty,
 \qquad U_t^\tau-U_t^0\longrightarrow\infty,
 \qquad
 \log Y_t^\tau=\frac{\alpha\log G}{2}t^2+O(t).
\end{equation}
For any $0<\tau_1<\tau_2<1$, every sufficiently late birth cohort prefers $\tau_2$ to $\tau_1$.
\end{proposition}

The transfer allows young households to consume and save from land rents, which grow with output. Their consumption is
\begin{equation}\label{eq:taxcy}
 c_t^{y,\tau}=(1-s)
 \left[\alpha(X_t^\tau)^{\alpha-1}
 +\tau(1-\alpha)(X_t^\tau)^\alpha\right].
\end{equation}
The wage component falls as robot services expand, but the transfer component rises. Moreover, the term proportional to $K_t^\tau$ in \eqref{eq:taxM} implies that an asymptotically positive fraction of existing robot services produces new robots:
\begin{equation}\label{eq:taxgrowth}
 \frac{K_{t+1}^\tau}{B_tK_t^\tau}
 \longrightarrow
 \frac{s\tau(1-\alpha)}{1-(1-s)\tau(1-\alpha)}.
\end{equation}
With manufacturing productivity increasing at every date, this investment supports accelerating output growth. Both generations consume positive limiting shares of output: $(1-s)\tau(1-\alpha)$ for the young and $1-(1-s)\tau(1-\alpha)$ for the old. 

Proposition~\ref{prop:policy} further provides a long-run comparison of all such taxes, in the sense that any higher rate eventually benefits later cohorts which may not be significantly weighted by current generations.
To address this, the next result 
constructs a tax policy that satisfies the explicit requirement that every generation born from date 0 onward benefits.

Let $z_t=(w_t+\tau_t d_t)/w_t$, the ratio of young households' disposable income to their wage. A government that targets $z_t$ transfers $(z_t-1)w_t$ and sets
\begin{equation}\label{eq:taxrule}
 \tau_t=\frac{\alpha(z_t-1)}{(1-\alpha)X_t}.
\end{equation}
Combining \eqref{eq:taxsaving}--\eqref{eq:taxarb} with the resource constraints yields
\begin{equation}\label{eq:zX}
 X_{t+1}=\alpha[(1-s)z_{t+1}+sB_tz_t].
\end{equation}
For a constant target $z_t=\kappa>1$ sufficiently close to one, this implies $X_t=\kappa X_t^0$ for $t\geq1$. Every generation born at $t\geq1$ then consumes $\kappa^\alpha$ times its consumption without taxes at each age. The initial young also gain. To prevent consumption when young from eventually falling, the government can increase the income target after a sufficiently late date.

\begin{proposition}\label{prop:timevarying}
For any $K_0\geq0$, set any $\Gamma>G^{(1-\alpha)/\alpha}$. There exist $\kappa>1$ and a finite date $t_*$ such that
\begin{equation}\label{eq:zpath}
 z_t=\begin{cases}
 \kappa,&0\leq t\leq t_*,\\
 \kappa\Gamma^{t-t_*},&t>t_*,
 \end{cases}
\end{equation}
is implemented by tax rates $\tau_t\in(0,1)$ satisfying \eqref{eq:taxrule}. Every generation born at date 0 or later consumes strictly more at both ages than in the equilibrium without taxes (the initial old consume less). Furthermore,
\begin{equation}\label{eq:vanishingtax}
 \tau_t\sim\frac{\Gamma}{s(1-\alpha)B_{t-1}}\longrightarrow0,
 \qquad c_t^y,c_t^o\longrightarrow\infty.
\end{equation}
\end{proposition}

The government delays growth in $z_t$ until robot manufacturing is sufficiently productive to preserve the consumption gains of every entering generation. Thereafter, the tax rate can fall because the rent base grows faster than the transfer required to support the income target. Consumption when young has a limiting growth rate of $\Gamma^\alpha G^{\alpha-1}-1>0$, while retirement consumption has a limiting growth rate of $(\Gamma G)^\alpha-1$. Thus the policy both benefits all entering generations and reverses the decline in their consumption when young.

\section{Conclusion}

Much of the public debate on artificial intelligence concerns the prospects of workers entering the labor market. Using US payroll data through June 2026, \citet{BrynjolfssonChandarChen2026} document a widening employment gap between young workers in occupations with high and low exposure to AI, with no comparable gap among experienced workers. Although this evidence does not establish a causal effect of AI on employment, it raises a question that is central to our analysis: how will individuals accumulate wealth if labor income, historically their principal source of saving, becomes increasingly scarce? The results presented here qualify the view that declining labor income necessarily impoverishes future generations. As technological progress lowers the cost of acquiring productive capital, the gains from saving can outweigh the decline in wages. Indeed, most parameter values drawn from the literature suggest that lifetime welfare increases even in the absence of government intervention. This result, however, conceals an increasingly unequal distribution of consumption over the life cycle.

These findings have implications for the debate over the taxation of automation. In a widely discussed interview, Bill Gates advocated taxing robots to compensate for the loss of tax revenue from human employment \citep{Delaney2017}. Responding to Gates, \citet{Summers2017} argued that redistribution should not come at the expense of technological progress. The model illustrates how these objectives can be reconciled: taxing the rents accruing to nonreproducible inputs rather than the production or use of robots can simultaneously raise welfare and accelerate capital accumulation. Moreover, the tax rate need not increase as automation proceeds. A growing base of rental income allows the government to finance increasing transfers at a declining tax rate.

The choice of tax base warrants particular attention. In his proposal for an American Equity Fund, \citet{Altman2021} anticipates that the scarcity of land will make it an increasingly valuable asset and proposes an annual tax of 2.5 percent on its market value. The model suggests that the opposite may occur. As technological progress raises the return on reproducible capital, the market value of land can decline even as its rents increase without bound. It is therefore important to distinguish the income generated by scarce productive assets from the market value of claims to that income when assessing the revenue potential of capital taxation.

Finally, the political economy of such reforms certainly deserves further investigation. While a suitably chosen sequence of transfers can benefit every generation born after the reform, the initial owners of capital are worse off. The generations with the most to gain from redistribution have yet to enter the economy, whereas those bearing its initial cost already own its productive assets. This asymmetry may help explain why policies that improve the welfare of future generations can nevertheless be difficult to implement.
\clearpage
\section*{Appendix: Proofs}
\setcounter{equation}{0}
\renewcommand{\theequation}{A\arabic{equation}}

\paragraph{Proof of Proposition~\ref{prop:equilibrium}.}
Equal asset returns reduce the household's problem to choosing saving $v$ to maximize $\log(w_t-v)+\beta\log(R_{t+1}v)$, with solution $v=sw_t$. Let $P_t=p_t/w_t$ denote the land price in units of the wage. Market clearing and \eqref{eq:arbitrage} imply
\begin{equation}\label{eq:proofbasic}
 P_t=s-M_t,\qquad
 B_tP_t=\frac{1-\alpha}{\alpha}X_{t+1}+P_{t+1},\qquad
 X_{t+1}=1+B_tM_t-M_{t+1}.
\end{equation}
Substitution yields
\begin{equation}\label{eq:Mrecursion}
 B_t(\alpha s-M_t)=1-\alpha+\alpha s-M_{t+1}.
\end{equation}
Feasibility requires $0\leq M_t\leq s$. Since $B_t\geq B_0>1$, forward iteration therefore implies $\alpha s-M_t=(1-\alpha)S_t$, uniquely.

The bound $0<S_t\leq1/(B_0-1)<\alpha s/(1-\alpha)$ ensures $0<M_t<\alpha s<s$ and $P_t>0$. Set $K_{t+1}=B_tM_t$, $X_t=1+K_t-M_t>1-s$, and prices as in \eqref{eq:prices} and \eqref{eq:baselineM}. These choices satisfy \eqref{eq:proofbasic}. The initial old consume $w_0K_0+d_0+p_0>0$; later old households receive the return on their saving. Factor payments exhaust output, so the household budgets and asset-market clearing imply goods-market clearing.

A zero-investment equilibrium is excluded by \eqref{eq:interiority}. If $M_t=0$, then $K_{t+1}=0$, $P_t=s$, $X_{t+1}\leq1$, and $P_{t+1}\leq s$. For land to yield at least the return on a new robot would require $B_ts\leq(1-\alpha)/\alpha+s$, contradicting \eqref{eq:interiority}. Finally, substituting \eqref{eq:baselineM} into $X_t=1+B_{t-1}M_{t-1}-M_t$ and using $B_{t-1}S_{t-1}=1+S_t$ establishes \eqref{eq:exactX}. Since $Y_t/w_t=1-s+sB_{t-1}$, goods-market clearing establishes \eqref{eq:exactconsumption}. \qed

\paragraph{Proof of Proposition~\ref{prop:welfare}.}
Equation~\eqref{eq:exactconsumption} implies, for $t\geq1$,
\begin{align}\label{eq:exactU}
 U_t={}&(1+\beta)\alpha\log\alpha+\log(1-s)+\beta\log s+\beta\log B_t\notag\\
 &-(1-\alpha)\{\log(1-s+sB_{t-1})+\beta\log(1-s+sB_t)\}.
\end{align}
Since $(1-s+sB_t)/(sB_t)\to1$, this expression equals $[\alpha(1+\beta)-1]t\log G$ plus a term converging to a finite constant. Directly differencing \eqref{eq:exactU} proves \eqref{eq:utilitygrowth}, the three limiting cases, and eventual decline when the coefficient is negative. The inequality $\alpha(1+\beta)<1$ is equivalent to $1-\alpha>s$. Comparing \eqref{eq:exactU} under two growth factors establishes the comparison of a given generation under different rates of technological progress. \qed

\paragraph{Equilibrium with taxes.}
The following identities apply to both policy propositions. Let $P_t=p_t/w_t$ and let
\begin{equation}\label{eq:Z}
 Z_t=\sum_{n=1}^{\infty}
 \frac{z_{t+n}}{\prod_{j=0}^{n-1}B_{t+j}}
\end{equation}
denote the present value of future young households' disposable income, in units of the current wage. Household saving and equal asset returns imply
\begin{equation}\label{eq:zconsumption}
 c_t^y=(1-s)z_tw_t,\qquad c_{t+1}^o=sB_tz_tw_{t+1}.
\end{equation}
Goods-market clearing establishes \eqref{eq:zX}. Also, $M_t+P_t=sz_t$, and \eqref{eq:taxarb} implies
\[
 B_t[P_t-(1-\alpha)sz_t]
 =1-\alpha z_{t+1}+P_{t+1}-(1-\alpha)sz_{t+1}.
\]
Forward iteration yields
\begin{equation}\label{eq:generalM}
 M_t=\alpha sz_t+\alpha Z_t-S_t,\qquad
 P_t=(1-\alpha)sz_t+S_t-\alpha Z_t.
\end{equation}

To justify the terminal condition, feasibility with $0\leq\tau_t\leq1$ requires $z_t\leq1+(1-\alpha)X_t/\alpha$. Applying this bound in \eqref{eq:zX} yields
\begin{equation}\label{eq:taxbound}
 X_{t+1}\leq
 \frac{s(1-\alpha)}{\alpha+s(1-\alpha)}B_tX_t+
 \frac{\alpha}{\alpha+s(1-\alpha)}(1-s+sB_t).
\end{equation}
After division by the cumulative product of manufacturing productivities, the coefficient on the preceding normalized input is strictly below one and the remaining terms are summable. Hence $X_{t+n}/\prod_{j=0}^{n-1}B_{t+j}\to0$ and the corresponding normalized sequence is summable. The same conclusions hold for $z_{t+n}$ and, because $0\leq M_t,P_t\leq sz_t$, for $M_{t+n}$ and $P_{t+n}$. This proves convergence of \eqref{eq:Z} and the vanishing terminal term in \eqref{eq:generalM}.

For any nonzero, nonnegative tax sequence announced at date 0, \eqref{eq:generalM} implies
\[
 M_0-M_0^0=\alpha s(z_0-1)+
 \alpha\sum_{n=1}^{\infty}
 \frac{z_n-1}{\prod_{j=0}^{n-1}B_j}>0.
\]
Thus $X_0<X_0^0$ and initial output falls. Since $z_0\geq1$ and the wage increases as $X_0$ falls, initial young consumption rises. Goods-market clearing implies that the initial old consume strictly less. This establishes their welfare loss under both policies.

\paragraph{Proof of Proposition~\ref{prop:policy}.}
Substituting $z_t=1+\tau(1-\alpha)X_t/\alpha$ into \eqref{eq:zX} yields
\begin{equation}\label{eq:taxXrecursion}
 X_{t+1}=\frac{\alpha(1-s+sB_t)+s\tau(1-\alpha)B_tX_t}
 {1-(1-s)\tau(1-\alpha)}.
\end{equation}
The resource constraint and the terminal condition established above imply
\[
 \sum_{n=1}^{\infty}\frac{X_{t+n}}{\prod_{j=0}^{n-1}B_{t+j}}=S_t+M_t.
\]
Using this identity to substitute for $Z_t$ in \eqref{eq:generalM} establishes
\[
 [1-\tau(1-\alpha)]M_t-s\tau(1-\alpha)X_t
 =\alpha s-(1-\tau)(1-\alpha)S_t.
\]
Together with $M_t+X_t=1+K_t$, this implies \eqref{eq:taxM} and
\begin{align}
 X_t&=\frac{[1-\tau(1-\alpha)](1+K_t)-\alpha s
 +(1-\tau)(1-\alpha)S_t}{1-(1-s)\tau(1-\alpha)},\label{eq:taxXprice}\\
 P_t&=\frac{(1-\tau)(1-\alpha)}{1-\tau(1-\alpha)}
 \left\{s\left[1+\frac{\tau(1-\alpha)}{\alpha}X_t\right]+S_t\right\}.\notag
\end{align}
Given $K_0$, these conditions uniquely determine aggregate quantities and prices. The maintained bound implies $M_t>0$; the numerator of $X_t$ exceeds $\alpha(1-s)$; and $P_t>0$. The household budgets, factor prices, and resource constraints then verify existence. The old receive positive income from robots, untaxed rents, and land sales. To exclude zero robot investment, note that $M_t=0$ would imply $X_t\geq1$, $X_{t+1}\leq1$, and $P_t\geq s[1+\tau(1-\alpha)/\alpha]$. For land to yield at least the return on robots would require
\[
 B_t\leq\frac{s+[(1-\alpha)/\alpha][1-(1-s)\tau]}
 {s[1+\tau(1-\alpha)/\alpha]}
 \leq1+\frac{1-\alpha}{\alpha s},
\]
contrary to \eqref{eq:interiority}.

Equation~\eqref{eq:taxM} is an affine recursion for capital whose coefficient on $B_tK_t$ is the positive constant in \eqref{eq:taxgrowth}; its additive term divided by $B_t$ is bounded above and bounded away from zero. Eventually the coefficient on $K_t$ exceeds two. Capital therefore diverges, and iteration implies
\begin{equation}\label{eq:taxlogK}
 \log K_t^\tau=\frac{\log G}{2}t(t-1)
 +t\log\left[\frac{B_0s\tau(1-\alpha)}{1-(1-s)\tau(1-\alpha)}\right]+O(1).
\end{equation}
The remainder is bounded because the successive relative additive corrections are summable. From \eqref{eq:taxXprice}, $X_t/K_t$ converges to $[1-\tau(1-\alpha)]/[1-(1-s)\tau(1-\alpha)]$. Equation~\eqref{eq:taxcy} and goods-market clearing then imply the stated limiting consumption shares, divergence of consumption at both ages, and
\[
 U_t^\tau=\frac{\alpha(1+\beta)\log G}{2}t^2+O(t).
\]
Since $U_t^0=O(t)$ by \eqref{eq:exactU}, the welfare comparison follows. Applying \eqref{eq:taxlogK} at two positive tax rates yields
\begin{align}\label{eq:taxranking}
 U_t^{\tau_2}-U_t^{\tau_1}
 =\alpha(1+\beta)t\log\left[
 \frac{\tau_2[1-(1-s)\tau_1(1-\alpha)]}
 {\tau_1[1-(1-s)\tau_2(1-\alpha)]}\right]+O(1).
\end{align}
The logarithm is positive when $\tau_2>\tau_1$.

For completeness, a permanent tax need not benefit every entering generation. Differentiating \eqref{eq:taxXrecursion} and \eqref{eq:zconsumption} at $\tau=0$, and letting $K_0\to\infty$ with other parameters fixed, yields
\begin{equation}\label{eq:transitionloss}
 \left.\frac{\partial U_1^\tau}{\partial\tau}\right|_{\tau=0}
 =-(1-\alpha)^2\frac{sB_0}{X_1^0}X_0^0+O(1)\longrightarrow-\infty.
\end{equation}
Here $X_1^0=\alpha(1-s+sB_0)$ is independent of $K_0$, while $X_0^0$ increases without bound. A sufficiently small positive tax therefore harms the generation born at date 1 when the initial robot stock is sufficiently large. \qed

\paragraph{Proof of Proposition~\ref{prop:timevarying}.}
Choose
\begin{equation}\label{eq:kappachoice}
 1<\kappa<\min\left\{\frac1\alpha,
 1+\frac{(1-\alpha)X_0^0}
 {\alpha[1+(1-\alpha)(s+S_0)]}\right\}.
\end{equation}
If $z_t=\kappa$ forever, \eqref{eq:generalM} implies positive investment and
\[
 P_t=\kappa(1-\alpha)s+(1-\kappa\alpha)S_t>0,
 \qquad X_0^\kappa=X_0^0-(\kappa-1)\alpha(s+S_0).
\]
Condition~\eqref{eq:kappachoice} ensures $X_0^\kappa>\alpha(\kappa-1)/(1-\alpha)$, so the initial tax rate is below one. For $t\geq1$, \eqref{eq:zX} implies $X_t^\kappa=\kappa X_t^0$. Since $X_t^0>1$ by \eqref{eq:interiority}, $\kappa<1/\alpha$ ensures tax rates below one at all these dates.

Now fix $\Gamma>G^{(1-\alpha)/\alpha}$ and consider \eqref{eq:zpath}. For $t\leq t_*$, the effect of the future increase on $Z_t$ satisfies
\begin{equation}\label{eq:Zbound}
 0\leq Z_t-\kappa S_t
 =\frac{\kappa}{\prod_{j=t}^{t_*-1}B_j}
 \sum_{n=1}^{\infty}\frac{\Gamma^n-1}{\prod_{j=0}^{n-1}B_{t_*+j}}
 \leq\frac{\kappa\Gamma}{B_{t_*}-\Gamma},
\end{equation}
when $B_{t_*}>\Gamma$. An empty product equals one. For $t>t_*$, $Z_t/z_t\leq\Gamma/(B_t-\Gamma)$. Choose $t_*\geq1$ sufficiently large that
\begin{align}
 B_{t_*}&>\Gamma\left[1+\frac{\alpha}{(1-\alpha)s}\right],\label{eq:Tchoice}\\
 \frac{\alpha\kappa\Gamma}{B_{t_*}-\Gamma}
 &<X_0^\kappa-\frac{\alpha(\kappa-1)}{1-\alpha},\notag\\
 \left[1+\frac{(1-s)(\Gamma-1)}{sB_{t_*}+1-s}\right]^{1-\alpha}
 &<\kappa^\alpha.\notag
\end{align}
Each condition holds for all sufficiently large $t_*$ because $B_{t_*}\to\infty$.

Equations~\eqref{eq:generalM} and \eqref{eq:Zbound} imply $P_t\geq\kappa(1-\alpha)s-\alpha\kappa\Gamma/(B_{t_*}-\Gamma)>0$ for $t\leq t_*$, and $P_t\geq z_t[(1-\alpha)s-\alpha\Gamma/(B_t-\Gamma)]>0$ thereafter. Investment is positive because $z_t\geq1$ and $Z_t\geq S_t$ imply $M_t\geq M_t^0>0$. At dates $1\leq t\leq t_*$, $X_t=\kappa X_t^0$, so the preceding tax-rate bound applies. For $t>t_*$,
\[
 \tau_t=\frac{1-1/z_t}
 {(1-\alpha)[(1-s)+sB_{t-1}/\Gamma]}<1
\]
by the first inequality in \eqref{eq:Tchoice}. At date 0, $X_0=X_0^\kappa-\alpha(Z_0-\kappa S_0)$; the second inequality ensures $X_0>0$ and $\tau_0<1$. Define $K_{t+1}=B_tM_t$ and prices by \eqref{eq:prices} and \eqref{eq:generalM}. The identities $B_tZ_t=z_{t+1}+Z_{t+1}$ and $B_tS_t=1+S_{t+1}$ verify the resource constraints, and the household budgets and equal returns verify equilibrium.

For dates $1\leq t\leq t_*$, young and old consumption are each $\kappa^\alpha$ times their values without taxes. For $t>t_*$, \eqref{eq:zX} and \eqref{eq:zconsumption} imply
\begin{equation}\label{eq:consumptioncomparison}
 \frac{c_t^o}{c_t^{o,0}}
 =z_{t-1}^\alpha
 \left[1+\frac{(1-s)(\Gamma-1)}{sB_{t-1}+1-s}\right]^{\alpha-1}>1,
 \qquad
 \frac{c_t^y}{c_t^{y,0}}=\Gamma\frac{c_t^o}{c_t^{o,0}}>1.
\end{equation}
The first inequality follows from the third condition in \eqref{eq:Tchoice} and $z_{t-1}\geq\kappa$. The initial young also consume more because $c_0^y/c_0^{y,0}=\kappa(X_0/X_0^0)^{\alpha-1}>1$; their retirement consumption rises by $\kappa^\alpha$. The initial-old loss follows from the earlier comparison. Thus every generation born at date 0 or later consumes more at both ages.

After the switch, $X_t=\alpha z_{t-1}[(1-s)\Gamma+sB_{t-1}]$. Hence the limiting growth factors of young and old consumption are $\Gamma^\alpha G^{\alpha-1}$ and $(\Gamma G)^\alpha$, respectively, both greater than one. Substitution in \eqref{eq:taxrule} proves \eqref{eq:vanishingtax}. \qed

\end{document}